\documentclass[
aps,
pra,
twocolumn,
superscriptaddress,
nofootinbib,
longbibliography
]{revtex4-2}

\usepackage{amsmath}
\usepackage{amssymb}
\usepackage{amsfonts}
\usepackage{physics}
\usepackage{bm}
\usepackage{graphicx}
\usepackage{tikz}

\usepackage[colorlinks=true,citecolor=blue,linkcolor=blue,urlcolor=blue]{hyperref}

\begin{document}

\title{All-optical generation and entanglement swapping of bosonic qutrits with Schrödinger-cat states}

\author{Shohei Kiryu}
\email{kiryu.opt@keio.jp}

\affiliation{Department of Electronics and Electrical Engineering, Keio University, Yokohama 223-8522, Japan}

\author{Haruki Aoki}
\affiliation{School of Mathematical and Physical Sciences, Keio University, Yokohama, Kanagawa 223-8522, Japan}

\author{Kazufumi Tanji}
\affiliation{Department of Electronics and Electrical Engineering, Keio University, Yokohama 223-8522, Japan}

\author{Junko Ishi-Hayase}
  \affiliation{School of Mathematical and Physical Sciences, Keio University, Yokohama, Kanagawa 223-8522, Japan}
  \affiliation{Center for Spintronics Research Network, Keio University, Yokohama, Kanagawa 223-8522, Japan}

\author{Masahiro Takeoka}
\affiliation{Department of Electronics and Electrical Engineering, Keio University, Yokohama 223-8522, Japan}
\affiliation{National Institute of Information and Communications Technology (NICT), Koganei, Tokyo 184-8795, Japan}

\date{\today}

\begin{abstract}
    Multi-component cat states can be used as qudits because their photon number modulo structure allows multiple orthogonal states to be constructed. However, optical methods for their generation and Bell measurements have not been sufficiently investigated. In this work, we propose a method for generating a three-component cat-qutrit state from a pair of two-component cat states using passive linear optics and photon-number-resolving detectors (PNRDs). We further show that cat-qutrit Bell-state generation and Bell measurement can also be implemented using these optical components. For ideal detectors, the probability of inconclusive events in the Bell measurement approaches zero as the average photon number increases. In contrast, for finite detection efficiency, photon loss causes misidentification of the Bell state, resulting in a trade-off between suppressing inconclusive events and identification accuracy. The cat-qutrit generation, Bell measurement, and entanglement swapping proposed in this work can be implemented using passive linear optics and PNRDs without requiring strong optical nonlinearities.

\end{abstract}

\maketitle

\section{Introduction}
    Entanglement generation between remote nodes is a fundamental process in distributed quantum information processing~\cite{cirac1999distributed,kimble2008quantum,monroe2014large,wehner2018quantum}. Qudits, which are high-dimensional quantum systems, have attracted attention as promising candidates for improving the ability to distribute entanglement between remote nodes~\cite{erhardAdvancesHighdimensionalQuantum2020,cozzolinoHighDimensionalQuantumCommunication2019a,tanji2026high}. In particular, qutrits are the simplest higher-dimensional extension of qubits and allow experimental demonstration~\cite{luoQuantumTeleportationHigh2019,huExperimentalHighDimensionalQuantum2020} for exploring high-dimensional quantum encoding. However, qutrits based on single photons require more complex photonic circuits than single-photon qubits, which increases loss and errors. For example, auxiliary photons~\cite{luoQuantumTeleportationHigh2019,huExperimentalHighDimensionalQuantum2020,Bhatti2025Heralding,tanji2026high} or nonlinear operations~\cite{Bianchi2025PredetectionSqueezing,Bianchi2025NonlinearProtocol,laha2026squeezingenhancedpairwisefusionphotonic} are necessary for qudit Bell measurements~\cite{calsamiglia2002generalized,laha2026auxiliaryschmidtrankresource}. Since Bell measurements on single-photon qudits using linear optics and photon detection are probabilistic, they introduce substantial overhead in photonic quantum information processing~\cite{knill2001scheme,okamoto2011realization,yao2012experimental}.

    As an alternative approach, bosonic codes have been proposed, in which quantum states are encoded in bosonic systems. Bosonic qutrit encodings based on the Gottesman–Kitaev–Preskill (GKP) code~\cite{Gottesman2001GKP} and cat codes~\cite{Cochrane1999Cat,Jeong2002Cat,Ralph2003Cat,denys2023quantum,even2025generalized} have been proposed. The generation of GKP qutrits requires high levels of squeezing in addition to multiple non-Gaussian resources~\cite{schmidt2024error,haussler2025quantum}. For these reasons, GKP qutrits are difficult to generate. We therefore focus on optical cat qutrits in this work.
    
    Cat codes provide an alternative approach to bosonic qutrit encoding. Multi-component cat states have been studied for applications to bosonic encoding~\cite{horoshko2016entanglement,grimsmo2020quantum,endo2025quantum,oe2026linear,john2026generalised}. Generation schemes for multi-component cat states that avoid strong optical nonlinearities have also been investigated~\cite{hastrup2020deterministic,thekkadath2020engineering,asavanant2021wave,hanamura2026beyond,kiryu2026linear}. 
    
    Three-component cat states are the simplest multi-component cat states that can be used as qutrits. A three-component cat state is a superposition of three coherent states with the same absolute value of the amplitude and phase angles separated by $2\pi/3$. By choosing appropriate relative phases, the state can be composed only of photon-number components belonging to a specific residue class modulo $3$. This structure allows three-component cat states to be regarded as qutrits. However, the generation of cat states with a prime number of components greater than two without strong optical nonlinearities is a nontrivial problem.
    In this context, three-component cat states have also been studied in nonlinear oscillator platforms such as three-photon Kerr parametric oscillators~\cite{kwon2026realisation,bruno2026quantum}.

    Despite these developments, an all-optical protocol for generating three-component cat states from two-component cat states using linear optics and photon-number-resolving detection (PNRD), without relying on strong optical nonlinearities, has not yet been proposed. Optical implementations of qutrit Bell measurements and entanglement swapping using three-component cat states have also not been sufficiently investigated.

    In this work, we propose an all-optical protocol for the conditional generation of three-component cat-qutrit states from two-component optical cat states using only passive linear optics and PNRDs. Furthermore, we construct cat-qutrit Bell states from the generated cat-qutrit states and show that cat-qutrit Bell measurements can be implemented using a three-mode beam splitter and PNRDs. We then apply this Bell measurement to entanglement swapping between cat-qutrit Bell states.

\section{Generation of three-component cat states}
\subsection{Cat qutrit states}   
    First, we introduce the basic notation used to define the cat-qutrit states. A coherent state is defined using the displacement operator $\hat{D}(\alpha)$ as
    \begin{equation}\label{Eq:CoherentState}
        \ket{\alpha} = \hat{D}(\alpha)\ket{0} = e^{\alpha\hat{a}^\dagger-\alpha^* \hat{a}}\ket{0} = e^{-\frac{|\alpha|^2}{2}} \sum_{n=0}^{\infty} \frac{\alpha^n}{\sqrt{n!}} \ket{n}.
    \end{equation}
    Here, $\hat{a}$ and $\hat{a}^\dagger$ are the annihilation and creation operators, respectively.

    Next, we define the cat-qutrit states. With $\omega=e^{i2\pi/3}$, the cat-qutrit states are defined as superpositions of three coherent states with amplitudes of the same absolute value and phase angles separated by $2\pi/3$:
    \begin{equation}\label{Eq:CatQutrit}
        \ket{C_k(\beta)} = \mathcal{N}_k \sum_{j=0}^{2}\omega^{-kj}\ket{\beta\omega^j}.
    \end{equation}
    Here, $k=0,1,2$, and $\mathcal{N}_k$ is the normalization constant. Using Eq.~\eqref{Eq:CoherentState}, the cat-qutrit states can be expanded in the photon-number basis as
    \begin{equation}
    \ket{C_k(\beta)} \propto \sum_{\ell=0}^{\infty}\frac{\beta^{3\ell+k}}{\sqrt{(3\ell+k)!}}\ket{3\ell+k}.
    \end{equation}
    Therefore, the states corresponding to different values of $k$ are mutually orthogonal, and ${\ket{C_k(\beta)}}_{k=0}^2$ forms an orthogonal basis for the cat qutrit.

\subsection{Heralded generation protocol}
    \begin{figure}[t]
        \centering
        \includegraphics[width=0.8\linewidth]{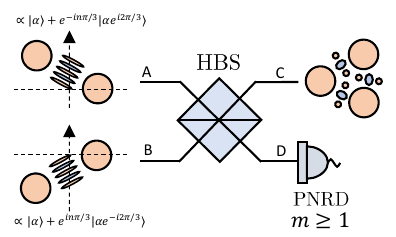}
        \caption{Optical setup for the generation of a three-component cat state.}
        \label{FIG1_GenerationSetup}
    \end{figure}
    We consider the generation of a cat-qutrit state from a pair of two-component cat state using a half beam splitter (HBS) and PNRDs. The optical setup for this generation protocol is shown in Fig.~\ref{FIG1_GenerationSetup}.

    First, we define the following superpositions of coherent states as the initial states:
    \begin{subequations}\label{Eq:InitialStates}
    \begin{equation}
      \ket{\psi_A} \propto \ket{\alpha} + e^{-in\pi/3}\ket{\alpha e^{i2\pi/3}},
    \end{equation}
    \begin{equation}
      \ket{\psi_B} \propto \ket{\alpha} + e^{in\pi/3}\ket{\alpha e^{-i2\pi/3}}.
    \end{equation}
    \end{subequations}
    Here, $n$ is an arbitrary positive integer ($n \ge 1$). The total state $\ket{\Psi_{\text{in}}}$ input to the HBS is the tensor product of the two states given in Eq.~\eqref{Eq:InitialStates} and can be expanded into the following four terms:
    \begin{equation}\label{eq:Psi_in}
    \begin{split}
      \ket{\Psi_{\text{in}}} =& \ket{\alpha}_A \ket{\alpha}_B + e^{in\pi/3}\ket{\alpha}_A \ket{\alpha e^{-i2\pi/3}}_B \\
      &+ e^{-in\pi/3}\ket{\alpha e^{i2\pi/3}}_A \ket{\alpha}_B + \ket{\alpha e^{i2\pi/3}}_A \ket{\alpha e^{-i2\pi/3}}_B.
    \end{split}
    \end{equation}

    Next, we apply the HBS to the initial state $\ket{\Psi_{\text{in}}}$. The total state $\ket{\Psi_{\text{out}}}$ after the HBS is given by
    \begin{equation}\label{eq:Psi_out}
    \begin{aligned}
        \ket{\Psi_{\text{out}}} \propto & \ket{\sqrt{2}\alpha}_C \ket{0}_D +\ket{-\frac{\alpha}{\sqrt{2}}}_C \ket{\sqrt{\frac{3}{2}}\alpha e^{i\pi/2}}_D\\
        &+ e^{in\pi/3}\ket{\frac{\alpha}{\sqrt{2}}e^{-i\pi/3}}_C \ket{\sqrt{\frac{3}{2}}\alpha e^{i\pi/6}}_D \\
        &+ e^{-in\pi/3}\ket{\frac{\alpha}{\sqrt{2}}e^{i\pi/3}}_C \ket{\sqrt{\frac{3}{2}}\alpha e^{i5\pi/6}}_D.
    \end{aligned}
    \end{equation}
    
    We then perform photon-number measurement on port D in Eq.~\eqref{eq:Psi_out} and post-select the events in which $m \ge 1$ photons are detected. The parameter $n$ determines the relative phases of the input states. We focus on the case in which the detected photon number $m$ satisfies $m=n$. For $m\ge1$, $\langle m|0\rangle_D=0$, and the first term vanishes. The overlap between a coherent state with amplitude $\beta e^{i\theta}$ and the photon-number state $\ket{m}$ is given by
    \begin{equation}\label{Eq:CoherentStateOverlap}
        \braket{m}{\beta e^{i\theta}} = e^{-|\beta|^2/2}\frac{\beta^m e^{im\theta}}{\sqrt{m!}}.
    \end{equation}
    Projecting the three non-vacuum components in port D onto $\bra{m}_D$, the phase factors become identical for $m=n$ and share the same factor $e^{in\pi/2}$. A detailed calculation of this phase alignment is given in Appendix~\ref{app:PhaseAlignment}.
    This common factor can be removed as a global phase and therefore does not affect the physical state. The resulting state $\ket{\psi_C^{(m=n)}}$ in port C can then be written as
    \begin{equation}\label{Eq:TargetState}
        \ket{\psi_C^{(m=n)}} \propto \ket{\frac{\alpha}{\sqrt{2}}e^{-i\pi/3}} + \ket{\frac{\alpha}{\sqrt{2}}e^{i\pi/3}} + \ket{-\frac{\alpha}{\sqrt{2}}}.
    \end{equation}
    Here, the absolute values of the three coherent-state amplitudes are all $|\alpha|/\sqrt{2}$, and their phase angles are $-\pi/3$, $\pi/3$, and $\pi$, respectively. Thus, their angular separations are $2\pi/3$. For $m=n$, the coefficients of the three components are equal. By setting $\beta=(\alpha/\sqrt{2})e^{-i\pi/3}$, the state in Eq.~\eqref{Eq:TargetState} corresponds to the cat-qutrit state $\ket{C_0(\beta)}$ defined in Eq.~\eqref{Eq:CatQutrit}.

\subsection{Success probability}
    \begin{figure}[t]
        \centering
        \includegraphics[width=0.9\linewidth]{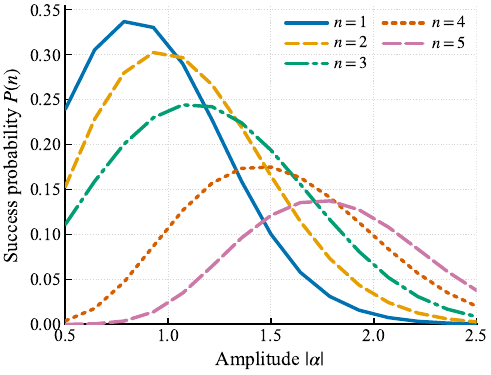}
        \caption{Success probability of the heralded three-component cat-state generation as a function of the input amplitude $\alpha$.}
        \label{FIG_generation_rate}
    \end{figure}
    We calculate the generation success probability. The three-component cat state in Eq.~\eqref{Eq:TargetState} is generated when the integer $n$, which determines the relative phases of the input states, is equal to the photon number $m$ detected at port D. In the following, we calculate the success probability of this event.

    To calculate the generation success probability, we first calculate the squared norm $N_{\text{in}}^2$ of the unnormalized state $\ket{\Psi_{\text{in}}}$ input to the HBS. Since the input state is $\ket{\Psi_{\text{in}}} = \ket{\psi_A} \otimes \ket{\psi_B}$, we calculate the norm of each state separately. The squared norm of $\ket{\psi_A}$ is given by
    \begin{equation}\label{eq:normOfpsi_a}
    \begin{split}
        ||\ket{\psi_A}||^2 &= 2 + e^{-in\pi/3}\braket{\alpha}{\alpha e^{i2\pi/3}} + e^{in\pi/3}\braket{\alpha e^{i2\pi/3}}{\alpha}\\
        &= 2 \left[ 1 + e^{-\frac{3}{2}|\alpha|^2} \cos\left(\frac{\sqrt{3}}{2}|\alpha|^2 - \frac{n\pi}{3}\right) \right].
    \end{split}
    \end{equation}
    The norm of $\ket{\psi_B}$ is exactly the same as eq.~\eqref{eq:normOfpsi_a}. Therefore, the total norm of the input state is given by
    \begin{equation}
    \begin{aligned}
        N_{\text{in}}^2 &= ||\ket{\psi_A}||^2 ||\ket{\psi_B}||^2 \\
        &= 4 \left[ 1 + e^{-\frac{3}{2}|\alpha|^2} \cos\left(\frac{\sqrt{3}}{2}|\alpha|^2 - \frac{n\pi}{3}\right) \right]^2.
    \end{aligned}
    \end{equation}

    Next, we consider the projection $\bra{n}_D$ corresponding to photon number measurement at port D. Since the amplitudes of the coherent states at port D in the second to fourth terms of Eq.~(\ref{eq:Psi_out}) have the same absolute value, we define $|\gamma_k| = \sqrt{3/2}|\alpha|$. The probability for detecting $n$ photons from the coherent state $\ket{\gamma_k}$ is given by $\braket{n}{\gamma_k} = e^{-|\gamma_k|^2/2} \gamma_k^n / \sqrt{n!}$. Using this expression for the three non-vacuum terms in Eq.~(\ref{eq:Psi_out}), the projection onto $n$ photons gives the same magnitude factor for all three terms. Separating this common factor from the conditional state in mode C, the squared norm of the unnormalized post-measurement state is given by
    \begin{equation}
        || _D\braket{n}{\Psi_{\text{out}}} ||^2 = e^{-\frac{3}{2}|\alpha|^2} \frac{1}{n!} \left(\frac{3}{2}|\alpha|^2\right)^n \left|\left|\ket{\psi_C^{(n)}}\right|\right|^2.
    \end{equation}
    Here, $\left|\left|\ket{\psi_C^{(n)}}\right|\right|^2$ is the unnormalized squared norm of the generated three-component cat state. Since the three coherent-state components are separated by relative angles of $2\pi/3$ and have the same distance $|\alpha|/\sqrt{2}$ from the origin in phase space, we obtain
    \begin{equation}
        \left|\left|\ket{\psi_C^{(n)}}\right|\right|^2 = 3 \left[ 1 + 2 e^{-\frac{3}{4}|\alpha|^2} \cos\left(\frac{\sqrt{3}}{4}|\alpha|^2\right) \right].
    \end{equation}

    The target generation probability, $P(n) = || _D\braket{n}{\Psi_{\text{out}}} ||^2 / N_{\text{in}}^2$, is therefore given exactly by
    \begin{equation}
        P(n) = \frac{ e^{-\frac{3}{2}|\alpha|^2} \frac{1}{n!} \left(\frac{3}{2}|\alpha|^2\right)^n \cdot 3 \left[ 1 + 2 e^{-\frac{3}{4}|\alpha|^2} \cos\left(\frac{\sqrt{3}}{4}|\alpha|^2\right) \right] }{ 4 \left[ 1 + e^{-\frac{3}{2}|\alpha|^2} \cos\left(\frac{\sqrt{3}}{2}|\alpha|^2 - \frac{n\pi}{3}\right) \right]^2 }.
    \end{equation}
    Figure~\ref{FIG_generation_rate} shows the generation probability as a function of the input amplitude $|\alpha|$ for detection events from one to five photons. For small $|\alpha|$, the low photon number components have larger weights, whereas the weights of the higher photon number components increase as $|\alpha|$ increases. As a result, the generation probability for each detection event is non-monotonic in $|\alpha|$ and reaches a maximum at a finite value of $|\alpha|$.

\subsection{Generation fidelity}
    \begin{figure}[t]
        \centering
        \includegraphics[width=0.9\linewidth]{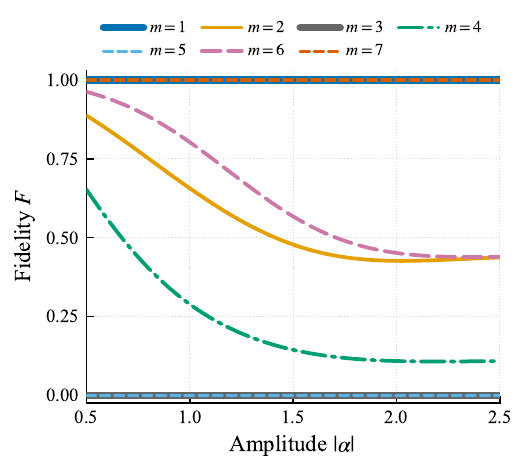}
        \caption{Fidelity between the target state generated by the $m=1$ photon-number detection and the conditional states generated by different photon-number detection outcomes $m=2,\ldots,7$. The input phases are fixed to those optimized for the $m=1$ detection event. The result shows that only detection outcomes satisfying $m=1 \mod 6$ reproduce the target state, while other outcomes lead to phase-mismatched three-component cat states.}
        \label{fig:fidelity_photon_number}
    \end{figure}
    We choose the relative phases of the input states such that the target three-component cat state is generated when $n$ photons are detected at port $D$. However, the photon-number measurement can also yield outcomes $m\neq n$. We therefore calculate the conditional states generated by these other detection outcomes.

    In the following, we fix the input phases to $\phi_A=-\pi/3$ and $\phi_B=\pi/3$, corresponding to the target detection outcome $n=1$. We define the state obtained for $m=1$ as the target state $\ket{\psi_{\mathrm{tar}}}$ and numerically calculate the fidelities $F_m = |\braket{\psi_{\mathrm{tar}}}{\psi_m}|^2$ with the conditional states $\ket{\psi_m}$ obtained for $m=2,3,\ldots,7$.

    Applying the photon number projection $\bra{m}_D$ to port $D$ in Eq.~\eqref{eq:Psi_out}, the first term $\ket{\sqrt{2}\alpha}_C\ket{0}_D$ vanishes for $m\geq 1$. The unnormalized state remaining at port $C$ can therefore be written as
    \begin{equation}
    \begin{aligned}
        \ket{\tilde{\psi}_m} \propto& e^{i\pi/3}\braket{m}{\zeta_2}\left|\frac{\alpha}{\sqrt{2}}e^{-i\pi/3}\right\rangle \\
        &+ e^{-i\pi/3}\braket{m}{\zeta_3}\left|\frac{\alpha}{\sqrt{2}}e^{i\pi/3}\right\rangle + \braket{m}{\zeta_4}\left|-\frac{\alpha}{\sqrt{2}}\right\rangle .
    \end{aligned}
    \end{equation}
    Here, the amplitudes of coherent state at port $D$ are defined as
    \begin{equation}
    \zeta_2=\sqrt{\frac{3}{2}}\alpha e^{i\pi/6},\quad \zeta_3=\sqrt{\frac{3}{2}}\alpha e^{i5\pi/6},\quad \zeta_4=\sqrt{\frac{3}{2}}\alpha e^{i\pi/2}.
    \end{equation}
    The photon number projection onto a coherent state is given by
    \begin{equation}
    \braket{m}{\zeta}=e^{-|\zeta|^2/2}\frac{\zeta^m}{\sqrt{m!}} .
    \end{equation}
    Since the three $\zeta_k$ have the same absolute value, the difference in the detected photon number $m$ appears only in the relative phases of the three components. Therefore, when the input phases are fixed for $m=1$, the state obtained for $m\neq 1$ generally becomes a cat-qutrit state with relative phases different from those of the target state.

    Figure~\ref{fig:fidelity_photon_number} shows the fidelity $F_m$ as a function of the input amplitude $|\alpha|$. For $m=3$ and $m=5$, the conditional states correspond to $\ket{C_1(\beta)}$ and $\ket{C_2(\beta)}$, respectively, and are therefore orthogonal to the target state $\ket{C_0(\beta)}$. For $m=7$, the same relative phases as for $m=1$ are obtained, and the conditional state is identical to the target state, giving $F_7=1$. For the other detection outcomes, the fidelity depends on the input amplitude. In the large-amplitude limit, it approaches $4/9$ for $m=2$ and $m=6$, and $1/9$ for $m=4$.

    These limiting values can be obtained analytically by neglecting the overlaps between different coherent states. When the input phases are fixed such that the target state is obtained for the detection outcome $m=1$, the conditional state obtained after detecting $m$ photons is approximately given in the large-amplitude limit by
    \begin{equation}
        \begin{split}
            \ket{\psi_m}\simeq\frac{1}{\sqrt{3}}\biggl[&e^{-i(m-1)\pi/3}\ket{\frac{\alpha}{\sqrt{2}}e^{-i\pi/3}}\\
            &+e^{i(m-1)\pi/3}\ket{\frac{\alpha}{\sqrt{2}}e^{i\pi/3}} +\ket{-\frac{\alpha}{\sqrt{2}}}\biggr].
        \end{split}
        \label{eq:conditional_state_large_alpha}
    \end{equation}
    Therefore, the fidelity with the target state is given by
    \begin{equation}
        F_m\longrightarrow\left|\frac{1+2\cos[(m-1)\pi/3]}{3}\right|^2 .
    \end{equation}
    From this expression, we obtain the following limiting values:
    \begin{equation}
        F_2,F_6\to\frac{4}{9},\quad F_3,F_5= 0,\quad F_4\to\frac{1}{9},\quad F_7= 1 .
    \end{equation}
    These analytical limiting values reproduce the numerical results shown in Fig.~\ref{fig:fidelity_photon_number}.

\subsection{Effects of detector imperfections}
    \begin{figure}[t]
        \centering
        \includegraphics[width=0.97\linewidth]{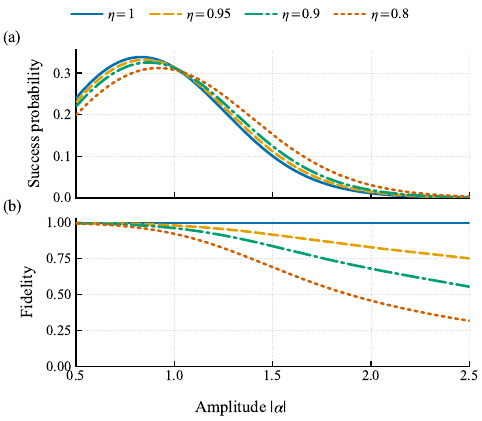}
        \caption{Effect of finite photon-number-detection efficiency on the heralded generation of a three-component cat state. (a) Success probability $P_{r}^{(\eta)}$ for obtaining the reported outcome $r=1$ as a function of the input amplitude $\alpha$. (b) Conditional fidelity $F_{r}^{(\eta)}$ with respect to the target state generated by ideal single-photon detection. The input phases are fixed to those optimized for the ideal $n=1$ detection event.}
        \label{fig:detector_imperfection}
    \end{figure}
    We consider the effect of finite detection efficiency of the PNRD on state generation. We neglect dark counts and model the detector imperfection as a loss channel immediately before the detector. Ideally, the measurement operation corresponding to the detection of $m$ photons at port $D$ is defined as
    \begin{equation}
        \Pi^{\text{ideal}}_\text{m} = \ket{m}\bra{m}.
    \end{equation}
    For a detector efficiency $\eta$, the probability that $r$ photons are reported when $k$ photons are incident on the detector is given by~\cite{sperling2012true,brida2012quantum}
    \begin{equation}
        p_{\eta}(r \mid k)=\frac{k!}{r!(k-r)!}\eta^{r}(1-\eta)^{k-r}.
    \end{equation}
    Therefore, the POVM element corresponding to the detection outcome $r$ is given by
    \begin{equation}
        \Pi_{r}^{(\eta)}=\sum_{k=r}^{\infty}\frac{k!}{r!(k-r)!}\eta^{r}(1-\eta)^{k-r}\ket{k}\bra{k}.
    \end{equation}

    First, we consider the output state projected by a PNRD with finite detection efficiency. We write the state after the HBS given in Eq.~\eqref{eq:Psi_out} as $\ket{\Psi_{\rm out}}_{CD}$. When the outcome $r$ is observed with imperfect detection, the unnormalized state at port $C$ is given by
    \begin{equation}\label{Eq:Output_Imperfections}
        \tilde{\rho}_{C}^{(r)}=\operatorname{Tr}_{D}\left[\left(I_{C}\otimes \Pi_{r}^{(\eta)}\right)\ket{\Psi_{\rm out}}\bra{\Psi_{\rm out}}\right].
    \end{equation}
    Since the POVM is diagonal in the photon number basis, Eq.~\eqref{Eq:Output_Imperfections} can be written as
    \begin{equation}\label{Eq:Output_Imperfections2}
    \tilde{\rho}_{C}^{(r)}=\sum_{k=r}^{\infty}p_{\eta}(r\mid k)\ket{\tilde{\psi}_{k}}\bra{\tilde{\psi}_{k}}.
    \end{equation}
    Here, we define the unnormalized conditional state at port $C$ corresponding to the ideal detection of $k$ photons at port $D$ as
    \begin{equation}
    \ket{\tilde{\psi}_{k}}={}_{D}\bra{k}\Psi_{\rm out}\rangle_{CD}.
    \end{equation}
    After normalization, Eq.~\eqref{Eq:Output_Imperfections} becomes
    \begin{equation}
    \rho_{C}^{(r)}=\frac{\tilde{\rho}_{C}^{(r)}}{P_{r}^{(\eta)}},
    \end{equation}
    where
    \begin{equation}
    P_{r}^{(\eta)}=\operatorname{Tr}\left[\tilde{\rho}_{C}^{(r)}\right]=\sum_{k=r}^{\infty}p_{\eta}(r\mid k)P_{k}^{\rm ideal},
    \end{equation}
    and the probability of detecting $k$ photons with an ideal detector is defined as
    \begin{equation}
    P_{k}^{\rm ideal}=\braket{\tilde{\psi}_{k}}{\tilde{\psi}_{k}}.
    \end{equation}

    Next, we calculate the fidelity between the ideal output state and the output state projected by a PNRD with finite detection efficiency. Using the state in Eq.~\eqref{Eq:TargetState} as the target state, we define the normalized conditional state obtained when $k=n$ photons are detected with an ideal detector as
    \begin{equation}
        \ket{\psi_{\rm tar}}=\ket{\psi_{k=n}}.
    \end{equation}
    Here, $\ket{\psi_k}$ is the normalized conditional state generated at port $C$ when $k$ photons are ideally detected at port $D$. The fidelity between the conditional state obtained when the imperfect detector reports $r$ photons and the target state is then given by
    \begin{equation}\label{Eq:Imperfect_Fidelity}
        F_{r}^{(\eta)}=\bra{\psi_{\rm tar}}\rho_{C}^{(r)}\ket{\psi_{\rm tar}}.
    \end{equation}
    Expanding Eq.~\eqref{Eq:Imperfect_Fidelity} as a mixture of the conditional states corresponding to the ideal photon-number outcomes $k$, we obtain
    \begin{equation}
        F_{r}^{(\eta)}=\frac{\sum_{k=r}^{\infty}p_{\eta}(r\mid k)P_{k}^{\rm ideal}F_{k}}{\sum_{k=r}^{\infty}p_{\eta}(r\mid k)P_{k}^{\rm ideal}},
    \end{equation}
    where $F_{k}$ is defined as
    \begin{equation}
        F_{k}=\left|\braket{\psi_{\rm tar}}{\psi_{k}}\right|^{2}.
    \end{equation}

    The numerical results for the effect of imperfect PNRD on state generation are shown in Fig.~\ref{fig:detector_imperfection}. Here, the input phases are chosen such that the target state is obtained for $n=1$, and the event in which the imperfect detector reports $r=1$ is treated as a successful event. 
    
    Figure~\ref{fig:detector_imperfection}(a) shows the probability $P_{r}^{(\eta)}$ that the imperfect detector reports $r=1$ as a function of the input amplitude $\alpha$. As the detection efficiency decreases, some events with an actual photon number $k=1$ are lost, while events with $k>1$ can also be reported as $r=1$ because of photon loss. 
    
    Figure~\ref{fig:detector_imperfection}(b) shows the fidelity $F_{r}^{(\eta)}$ of the conditional state obtained under the same conditions. For $\eta=1$, the reported outcome $r=1$ corresponds to the ideal detection of $k=1$ photon, and the conditional state is identical to the target state. For $\eta<1$, events with an actual photon number $k>1$ can be reported as $r=1$. As shown in the previous subsection, detection outcomes with $k\neq 1$ generally produce relative phases among the three coherent-state components that differ from those of the target state. These contributions therefore reduce the fidelity of the conditional state. In particular, for large $\alpha$, the weights of higher photon number components increase, making the effect of this misidentification more pronounced.

\section{Entanglement swapping of three-component cat states}
\subsection{Generation of Bell states}
    A cat-qutrit Bell state can be generated from a cat-qutrit state and a vacuum state using an HBS. We first describe this generation procedure. As the initial state, we use the following cat-qutrit state with amplitude $\sqrt{2}\beta$:
    \begin{equation}\label{Eq:CatQutrit2}
        \ket{C_0(\sqrt{2}\beta)} = \mathcal{N}_0 \sum_{j=0}^{2}\ket{\sqrt{2}\beta\omega^j}.
    \end{equation}
    We prepare this state in mode $A$ and input the vacuum state into mode $B$. After these states are input to the HBS, the output state is given by
    \begin{equation}\label{Eq:CatQutritBellState}
    \begin{aligned}
        \ket{\Phi^{(0)}_{\mathrm{cat}}(\beta)}_{AB}&=\hat{U}_{\mathrm{BS}}\ket{C_0(\sqrt{2}\beta)}_A\ket{0}_B \\
        &= \mathcal{N}_{\mathrm{Bell}}\sum_{j=0}^{2}\ket{\beta_j}_A\ket{\beta_j}_B.
    \end{aligned}
    \end{equation}
    Here, $\beta_j=\beta\omega^j$, and $\mathcal{N}_{\mathrm{Bell}}$ is the normalization constant.

    In Eq.~\eqref{Eq:CatQutritBellState}, the coherent-state components with the same index $j$ are correlated between modes $A$ and $B$. In the large-amplitude limit, the overlaps between different coherent states can be neglected, and ${\ket{\beta_j}}_{j=0}^{2}$ can be regarded as an approximate qutrit basis. In this limit, the state in Eq.~\eqref{Eq:CatQutritBellState} corresponds to a maximally entangled qutrit Bell state.

    \begin{figure}[t]
        \centering
        \includegraphics[width=0.8\linewidth]{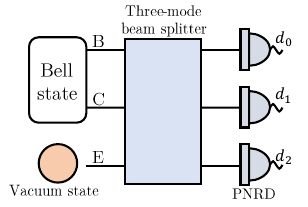}
        \caption{Optical setup for cat-qutrit Bell measurement.}
        \label{FIG5_SeyupOfBellMeasurement}
    \end{figure}
\subsection{Bell measurement}
    We construct a Bell measurement for the cat-qutrit Bell states using a three-mode beam splitter and PNRDs. The optical setup is shown in Fig.~\ref{FIG5_SeyupOfBellMeasurement}. All additions and subtractions of the indices are understood modulo $3$. We define the cat-qutrit Bell states as
    \begin{equation}\label{Eq:CatQutritBellBasis}
        \ket{\Phi_{\ell,\nu}^{\mathrm{cat}}}_{BC}=\mathcal{N}_{\ell,\nu}\sum_{j=0}^{2}\omega^{\nu j}\ket{\beta_j}_{B}\ket{\beta_{j+\ell}}_{C}.
    \end{equation}
    Here, $\ell=0,1,2$ is the shift index, $\nu=0,1,2$ is the phase index, and $\mathcal{N}_{\ell,\nu}$ is the normalization constant. In the large-amplitude limit, the three coherent states ${\ket{\beta_j}}_{j=0}^{2}$ are approximately orthogonal. In this limit, we denote the orthogonal qutrit basis corresponding to each coherent state $\ket{\beta_j}$ by $\ket{j}$. Equation~\eqref{Eq:CatQutritBellBasis} then corresponds to the following ideal qutrit Bell state:
    \begin{equation}\label{Eq:IdealQutritBellBasis}
        \ket{\Phi_{\ell,\nu}^{(0)}}_{BC}=\frac{1}{\sqrt{3}}\sum_{j=0}^{2}\omega^{\nu j}\ket{j}_{B}\ket{j+\ell}_{C}.
    \end{equation}

    To measure these Bell states, we introduce an ancillary vacuum mode $E$ in addition to the two measured modes $B$ and $C$. The three modes $B$, $C$, and $E$ are interfered using a three-mode beam splitter~\cite{spagnolo2013three}. We denote the output modes by $d_0,d_1,d_2$ and the annihilation operators of modes $B,C,E$ by $\hat{b}, \hat{c}, \hat{e}$, respectively. The annihilation operator of the output mode $d_s$ is then given by
    \begin{equation}
        \hat{d}_s=\frac{1}{\sqrt{3}}\left(\hat{b}-\omega^{-s}\hat{c}+\omega^{s}\hat{e}\right),\quad (s=0,1,2)
    \end{equation}
    This transformation is unitary and applies the same linear transformation to the amplitudes of coherent states. Therefore, each component $\ket{\beta_j}_{B}\ket{\beta_{j+\ell}}_{C}\ket{0}_{E}$ of the Bell state is transformed as
    \begin{equation}\label{Eq:TritterCoherentComponent}
        \ket{\beta_j}_{B}\ket{\beta_{j+\ell}}_{C}\ket{0}_{E}\rightarrow\bigotimes_{s=0}^{2}\ket{\lambda_{s,\ell}\beta_j}_{d_s},
    \end{equation}
    where
    \begin{equation}\label{Eq:LambdaDefinition}
        \lambda_{s,\ell}=\frac{1-\omega^{\ell-s}}{\sqrt{3}}.
    \end{equation}
    From Eq.~\eqref{Eq:LambdaDefinition}, $\lambda_{s,\ell}=0$ for $s=\ell$. Therefore, for a Bell component with shift index $\ell$, the output mode $d_\ell$ is always in the vacuum state. For $s\neq\ell$, $|\lambda_{s,\ell}|=1$, and coherent states with amplitude $|\bar{\beta}|$ appear in the other two output modes. Thus, the shift index $\ell$ can be determined from which output mode is detected as vacuum.

    We then perform PNRD on the three output modes and denote the measurement outcomes by $(n_0,n_1,n_2)$. The total detected photon number is defined as
    \begin{equation}\label{Eq:TotalPhotonNumber}
        N=n_0+n_1+n_2.
    \end{equation}
    The phase index $\nu$ can then be determined from
    \begin{equation}\label{Eq:PhaseLabelReadout}
        \nu\equiv-N\pmod{3}.
    \end{equation}
    This selection rule follows from projecting each component of the Bell state onto the photon number basis, which gives a $j$-dependent coefficient $\omega^{j(\nu+N)}$. Summing over the three components gives a non-zero result only when $(\nu+N)\bmod3=0$. A detailed derivation is given in Appendix~\ref{sec:BellMeasurementDetails}. From Eqs.~\eqref{Eq:TritterCoherentComponent} and~\eqref{Eq:PhaseLabelReadout}, the shift label $\ell$ is determined from the measurement outcome, while the phase label $\nu$ is determined from the total detected photon number modulo $3$. For finite amplitudes, zero photons can also be detected in output modes that should ideally be non-vacuum. We therefore treat events in which zero photons are detected in more than one output mode as inconclusive. In the large-amplitude limit, these inconclusive events are exponentially suppressed, allowing the nine Bell states labeled by $(\ell,\nu)$ to be distinguished.

\subsection{Entanglement swapping}
    We consider entanglement swapping of cat-qutrit Bell states using the Bell measurement. As the initial state, we assume that cat-qutrit Bell states are shared between modes $A$ and $B$ and between modes $C$ and $D$, respectively, as
    \begin{equation}\label{Eq:InitialTwoBellStates}
        \ket{\Psi_0}_{ABCD}=\ket{\Phi_{0,0}^{\mathrm{cat}}}_{AB}\ket{\Phi_{0,0}^{\mathrm{cat}}}_{CD}.
    \end{equation}
    This state can be written in terms of coherent states as
    \begin{equation}\label{Eq:InitialTwoBellStatesCoherent}
    \begin{aligned}
        \ket{\Psi_0}_{ABCD}&\propto\sum_{j=0}^{2}\sum_{k=0}^{2}\ket{\beta_j}_{A}\ket{\beta_j}_{B}\ket{\beta_k}_{C}\ket{\beta_k}_{D}\\
        &=\sum_{\ell=0}^{2}\sum_{j=0}^{2}\ket{\beta_j}_{A}\ket{\beta_j}_{B}\ket{\beta_{j+\ell}}_{C}\ket{\beta_{j+\ell}}_{D},
    \end{aligned}
    \end{equation}
    where we have replaced $k$ with $j+\ell$. We perform a cat-qutrit Bell measurement on modes $B$ and $C$. Conditioned on the measurement outcome, modes $A$ and $D$ are projected onto a cat-qutrit Bell state without direct interaction between them.

    Next, we consider the case in which the vacuum state is observed in only one output mode, denoted by $d_\ell$. In this case, the unnormalized state remaining in modes $A$ and $D$ is given by
    \begin{equation}\label{Eq:ConditionalADCatState}
        \ket{\widetilde{\Psi}_{AD}^{(\ell,\nu)}}\propto\sum_{j=0}^{2}\omega^{-j\nu}\ket{\beta_j}_{A}\ket{\beta_{j+\ell}}_{D}.
    \end{equation}

    As in Eq.~\eqref{Eq:IdealQutritBellBasis}, we regard ${\ket{j}}_{j=0}^{2}$ as an approximate qutrit basis. In the large-amplitude limit, the normalized state in Eq.~\eqref{Eq:ConditionalADCatState} can be approximated as
    \begin{equation}\label{Eq:ConditionalADIdealState}
        \ket{\Psi_{AD}^{(\ell,\nu)}}\simeq\frac{1}{\sqrt{3}}\sum_{j=0}^{2}\omega^{-j\nu}\ket{j}_{A}\ket{j+\ell}_{D}.
    \end{equation}
    This is a qutrit Bell state determined by the measurement outcome $(\ell,\nu)$.

    Finally, we describe the local corrections determined by the measurement outcome. The standard qutrit Pauli operators are defined as
    \begin{subequations}\label{Eq:QutritPauli}
    \begin{equation}\label{Eq:QutritPaulix}
        X\ket{j}=\ket{j+1},
    \end{equation}
    \begin{equation}\label{Eq:QutritPauliz}
        Z\ket{j}=\omega^j\ket{j}.
    \end{equation}
    \end{subequations}  
    From Eqs.~\eqref{Eq:TritterCoherentComponent} and~\eqref{Eq:PhaseLabelReadout}, the shift index $\ell$ is obtained from the position of the mode in which the vacuum state is detected, while the phase index $\nu$ is obtained from the total detected photon number $N$ modulo $3$. Therefore, applying $Z_A^{\nu}X_D^{-\ell}$ to Eq.~\eqref{Eq:ConditionalADIdealState} according to the measurement outcomes $\ell$ and $\nu$ gives
    \begin{equation}\label{Eq:CorrectedBellState}
        Z_A^{\nu}X_D^{-\ell}\ket{\Psi_{AD}^{(\ell,\nu)}}=\frac{1}{\sqrt{3}}\sum_{j=0}^{2}\ket{j}_{A}\ket{j}_{D}.
    \end{equation}
    Here, the Pauli operator $Z_A^{\nu}X_D^{-\ell}$ that transforms the state in Eq.~\eqref{Eq:ConditionalADIdealState} into that in Eq.~\eqref{Eq:CorrectedBellState} is uniquely determined by the measurement outcome $(\ell,\nu)$. Therefore, instead of physically applying the local correction, we record the measurement outcome $(\ell,\nu)$ and track the required local Pauli operator classically. In this case, the state in Eq.~\eqref{Eq:ConditionalADIdealState} can be treated as equivalent to that in Eq.~\eqref{Eq:CorrectedBellState} in the Pauli frame. Thus, the Bell measurement on modes $B$ and $C$ realizes entanglement swapping between modes $A$ and $D$.

\subsection{Evaluation of Entanglement Swapping}
    We assume ideal PNRD and analytically evaluate the success probability of entanglement swapping in this protocol. We evaluate the success probability of the Bell measurement on modes $B$ and $C$ as the success probability for entanglement swapping and do not include the probability of preparing the initial Bell states.

    In the following, we introduce the function
    \begin{equation} \label{eq:G_function}
        \mathcal{G}_c(x)=\sum_{N=0}^{\infty}\frac{x^N}{N!}\delta_{N\equiv c\;(\mathrm{mod}\; 3)} 
    \end{equation}
    to extract the components for which the total detected photon number $N$ belongs to a specific residue class. Here, $c=0,1,2$, and
    \begin{equation} 
        \delta_{N\equiv c\;(\mathrm{mod}\;3)}=
        \begin{cases}
        1, & \text{if } N\equiv c\;(\mathrm{mod}\;3),\\
        0, & \text{otherwise}.
        \end{cases}
    \end{equation}

    For a Bell component with shift index $\ell$, the output mode $d_\ell$ is in the vacuum state, while the other two output modes, denoted by $d_s$ and $d_t$, contain coherent states with an average photon number $\mu=|\beta|^2$. The photon numbers in these two modes therefore follow independent Poisson distributions, and the probability of detecting $n_s$ and $n_t$ photons is
    \begin{equation}
        P_0(n_s,n_t)=e^{-2\mu}\frac{\mu^{n_s+n_t}}{n_s!n_t!}.
    \end{equation}
    For the Bell state $\ket{\Phi_{\ell,\nu}^{\mathrm{cat}}}$, Eq.~\eqref{Eq:PhaseLabelReadout} implies that the photon-number detection outcomes must satisfy
    \begin{equation}
        n_s+n_t\equiv -\nu\pmod{3}.
    \end{equation}
    We define $c_\nu\equiv -\nu\pmod{3}$. The unnormalized probability for the PNRD outcome $(n_s,n_t)$ can then be written as
    \begin{equation}
        \widetilde{P}(n_s,n_t|\ell,\nu)=e^{-2\mu}\frac{\mu^{n_s+n_t}}{n_s!n_t!}\delta_{n_s+n_t\equiv c_\nu\;(\mathrm{mod}\;3)}.
        \label{eq:widetildeP}
    \end{equation}

    To normalize the distribution in Eq.~\eqref{eq:widetildeP}, we sum over all allowed photon-number outcomes:
    \begin{equation}\label{eq:Z_c_c1}
        \begin{split}
            Z_{c_\nu}&=\sum_{n_s,n_t=0}^{\infty}\widetilde{P}(n_s,n_t|\ell,\nu)\\
            &=e^{-2\mu}\sum_{\substack{N=0\\N\equiv c_\nu\;(\mathrm{mod}\;3)}}^{\infty}\mu^N\sum_{n_s=0}^{N}\frac{1}{n_s!(N-n_s)!}.
        \end{split}
    \end{equation}
    The inner sum can be rewritten using the sum of binomial coefficients as
    \begin{equation}\label{eq:SumOfBinomial}
        \begin{split}
        \sum_{n_s=0}^{N}\frac{1}{n_s!(N-n_s)!}
        &=
        \frac{1}{N!}\sum_{n_s=0}^{N}{}_N C_{n_s}\\
        &=
        \frac{(1+1)^N}{N!}=\frac{2^N}{N!}.
    \end{split}
    \end{equation}
    Using Eq.~\eqref{eq:SumOfBinomial}, Eq.~\eqref{eq:Z_c_c1} becomes
    \begin{equation}
        \begin{split}
            Z_{c_\nu}&=e^{-2\mu}\sum_{\substack{N=0\\N\equiv c_\nu\;(\mathrm{mod}\;3)}}^{\infty}\frac{(2\mu)^N}{N!}\\
            &=e^{-2\mu}\mathcal{G}_{c_\nu}(2\mu).
        \end{split}
    \end{equation}
    Therefore, the normalized photon-number distribution:
    \begin{equation}
        P(n_s,n_t|\ell,\nu)=\frac{\mu^{n_s+n_t}}{n_s!n_t!}\frac{\delta_{n_s+n_t\equiv c_\nu\;(\mathrm{mod}\;3)}}{\mathcal{G}_{c_\nu}(2\mu)}.
    \end{equation}

    A unique Bell-measurement outcome is obtained when at least one photon is detected in each of the two output modes other than $d_\ell$. The corresponding success probability is the probability that vacuum is observed in exactly one of the three output modes and is given by
    \begin{equation} \label{eq:Ideal_P_1vac_SUM}
        P_{\mathrm{1vac}}^{(\eta=1)}(\nu)=\sum_{\substack{n_s\ge1,n_t\ge1\\n_s+n_t\equiv c_\nu\;(\mathrm{mod}\;3)}}\frac{\mu^{n_s+n_t}}{n_s!n_t!}\frac{1}{\mathcal{G}_{c_\nu}(2\mu)} .
    \end{equation}
    Using Eq.~\eqref{eq:Ideal_P_1vac_SUM}, the sum in Eq.~\eqref{eq:G_function} can be written as
    \begin{equation} \label{eq:Ideal_P_1vac}
        P_{\mathrm{1vac}}^{(\eta=1)}(\nu)=\frac{\mathcal{G}_{c_\nu}(2\mu)-2\mathcal{G}_{c_\nu}(\mu)+\delta_{c_\nu,0}}{\mathcal{G}_{c_\nu}(2\mu)} .
    \end{equation}
    Here, the term $2\mathcal{G}_{c_\nu}(\mu)$ subtracts the events in which zero photons are detected in either $d_s$ or $d_t$. The event in which zero photons are detected in both $d_s$ and $d_t$ is subtracted twice, and this is corrected by the term $\delta_{c_\nu,0}$. On the other hand, when zero photons are detected in two or more output modes, the output mode that was originally in the vacuum state cannot be uniquely identified. We therefore treat such events as inconclusive. For an ideal three-mode beam splitter, the mode $d_\ell$ is always in the vacuum state, and the probability of an inconclusive event is given by
    \begin{equation} 
        P_{\mathrm{inc}}^{(\eta=1)}(\nu)=1-P_{\mathrm{1vac}}^{(\eta=1)}(\nu) .
    \end{equation}

    For ideal detectors, there is no photon loss, and the total detected photon number satisfies the modulo-$3$ selection rule in Eq.~\eqref{Eq:PhaseLabelReadout}. Thus, for events in which exactly one vacuum output is observed, not only the shift index $\ell$ but also the phase index $\nu$ is correctly identified. Thus, for ideal detectors, the probability of correctly identifying the Bell label is
    \begin{equation} 
        P_{\mathrm{corr}}^{(\eta=1)}(\nu)=P_{\mathrm{1vac}}^{(\eta=1)}(\nu) ,
    \end{equation}
    whereas the misidentification probability is
    \begin{equation} 
        P_{\mathrm{wrong}}^{(\eta=1)}(\nu)=0 .
    \end{equation}
    Therefore, at finite amplitudes, inconclusive events occur when zero photons are detected in an output mode that should be non-vacuum. However, the Bell label is never misidentified for events classified as successful.

    In the large-amplitude limit, $\mu\gg1$, we have $\mathcal{G}_c(x)\simeq e^x/3$. Equation~\eqref{eq:Ideal_P_1vac} is approximated as
    \begin{equation} 
    P_{\mathrm{1vac}}^{(\eta=1)}(\nu)\simeq 1-2e^{-\mu} .
    \end{equation}
    Thus, the probability of an inconclusive event is
    \begin{equation} \label{eq:ideal_O_inc}
    P_{\mathrm{inc}}^{(\eta=1)}(\nu)\simeq 2e^{-\mu} 
    \end{equation}
    and is exponentially suppressed. Thus, with ideal PNRDs, the Bell-label identification accuracy is unity for all conclusive events, and finite $\beta$ only reduces the Bell-measurement success probability. In the large-amplitude qutrit limit, this corresponds to unit conditional fidelity. In the large-amplitude limit, the probability of an inconclusive event is given by Eq.~\eqref{eq:ideal_O_inc}. Therefore, the Bell-measurement success probability approaches unity as the mean photon number $\mu=|\beta|^2$ increases.
    
    \begin{figure}[t]
        \centering
        \includegraphics[width=0.97\linewidth]{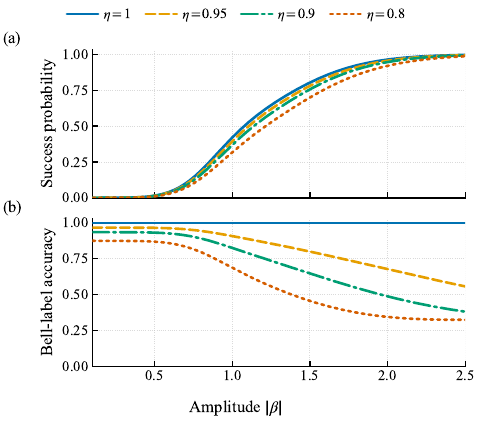}
        \caption{Average performance of lossy cat-qutrit entanglement swapping. (a) Bell-measurement success probability and (b) conditional probability of correct Bell-label identification as functions of the cat amplitude $|\beta|$ for different detector efficiencies $\eta$.}
        \label{fig:LossyEntanglementSwapping}
    \end{figure}
\subsection{Effects of finite detector efficiency on entanglement swapping}
    We analyze the effects of finite PNRD efficiency on the Bell measurement and entanglement swapping. Here, we model detector imperfections as a loss channel before the detector and neglect dark counts. We denote the detection efficiency by $\eta$ and the probability that $r$ photons are reported when $k$ photons are incident on the detector by $B_{\eta}(r|k)$.

    Ideally, for a Bell component with shift index $\ell$, the output mode $d_{\ell}$ is always in the vacuum state, while coherent states with amplitudes of absolute value $|\beta|$ appear in the other two output modes. We denote these two non-vacuum output modes by $s$ and $t$, and the reported photon numbers by $r_s$ and $r_t$, respectively. We further define $R=r_s+r_t$.
    We denote the photon numbers in the two non-vacuum output modes under ideal detection by $n_s$ and $n_t$. The conditional probability of reporting $(r_s,r_t)$ is given by
    \begin{equation}
        B_\eta(r_s|n_s)B_\eta(r_t|n_t),
    \end{equation}
    where
    \begin{equation}
        B_\eta(r|n)={}_n\mathrm{C}_r \eta^r(1-\eta)^{n-r}.
    \end{equation}
    When the total reported photon number is $R$, the number of lost photons modulo $3$ is $(c_\nu-R)\bmod 3$. Summing over all loss events satisfying this condition, the probability distribution of the reported photon numbers $(r_s,r_t)$ for a detector with finite detection efficiency is given by
    \begin{equation}
        P_{\eta}(r_s,r_t|\nu)=\frac{(\eta\mu)^R}{r_s!r_t!}\frac{\mathcal{G}_{c_\nu-R}\!\left(2(1-\eta)\mu\right)}{\mathcal{G}_{c_\nu}(2\mu)}.
        \label{eq:lossy_report_distribution}
    \end{equation}
    Here, the subscript $c_\nu-R$ of $\mathcal{G}$ is taken modulo $3$. The factor $\mathcal{G}_{c_\nu-R}(2(1-\eta)\mu)$ represents the photon loss events allowed for the reported total photon number $R$. If photon loss changes the total detected photon number modulo $3$, the phase index is incorrectly identified.

    For finite detection efficiency, we also define a Bell measurement as successful when at least one photon is reported in each of the two non-vacuum output modes $d_s$ and $d_t$, that is, when $r_s\geq 1$ and $r_t\geq 1$. Therefore, by the inclusion-exclusion principle, the probability of a conclusive event is
    \begin{equation}
    \begin{split}
        P_{\mathrm{conc}}^{(\eta)}(\nu)=&1-P_{\eta}(r_s=0|\nu)-P_{\eta}(r_t=0|\nu)\\
        &+P_{\eta}(r_s=0,r_t=0|\nu).
    \end{split}
    \label{eq:lossy_conclusive_inclusion_exclusion}
    \end{equation}
    From Eq.~\eqref{eq:lossy_report_distribution}, the probability that zero photons are reported in both detectors is
    \begin{equation}
        P_{\eta}(r_s=0,r_t=0|\nu)=\frac{\mathcal{G}_{c_\nu}(2(1-\eta)\mu)}{\mathcal{G}_{c_\nu}(2\mu)}.
        \label{eq:lossy_conclusive_inclusion_exclusion_r00}
    \end{equation}
    The probability that zero photons are reported in either one of the detectors is
    \begin{equation}
        P_{\eta}(r_s=0|\nu)=P_{\eta}(r_t=0|\nu)=\frac{\mathcal{G}_{c_\nu}((2-\eta)\mu)}{\mathcal{G}_{c_\nu}(2\mu)}.
        \label{eq:lossy_conclusive_inclusion_exclusion_r0}
    \end{equation}
    Substituting Eqs.~\eqref{eq:lossy_conclusive_inclusion_exclusion_r00} and~\eqref{eq:lossy_conclusive_inclusion_exclusion_r0} into Eq.~\eqref{eq:lossy_conclusive_inclusion_exclusion}, we obtain
    \begin{equation}
        P^{(\eta)}_{\mathrm{conc}}(\nu)=\frac{\mathcal{G}_{c_\nu}(2\mu)-2\mathcal{G}_{c_\nu}((2-\eta)\mu)+\mathcal{G}_{c_\nu}(2(1-\eta)\mu)}{\mathcal{G}_{c_\nu}(2\mu)}.
        \label{eq:lossy_conclusive_probability}
    \end{equation}
    The corresponding probability of an inconclusive event is defined as follows.
    \begin{equation} 
        P^{(\eta)}_{\mathrm{inc}}(\nu)=1-P^{(\eta)}_{\mathrm{conc}}(\nu). \label{eq:lossy_inconclusive_probability} 
    \end{equation}
    In the limit $\eta=1$, Eq.~\eqref{eq:lossy_conclusive_probability} reduces to the ideal detector result $P^{(\eta=1)}_{\mathrm{conc}}(\nu)=\{\mathcal{G}_{c_\nu}(2\mu)-2\mathcal{G}_{c_\nu}(\mu)+\delta_{c_\nu,0}\}/\mathcal{G}_{c_\nu}(2\mu)$. For $0<\eta<1$, the large-amplitude limit gives the following approximation.
    \begin{equation} 
        P^{(\eta)}_{\mathrm{inc}}(\nu)\simeq 2e^{-\eta\mu}-e^{-2\eta\mu}. 
    \label{eq:lossy_inconclusive_asymptotic} 
    \end{equation}
    Thus, even for finite detection efficiency, inconclusive events are exponentially suppressed as $\eta\mu$ increases.

    Next, for successful Bell-measurement events, we evaluate the misidentification of the phase index caused by photon loss. We define the residue of the total reported photon number $R$ modulo $3$ as $q=R\pmod 3$. The probability that the Bell measurement is successful and that $R\bmod 3=q$ is defined as
    \begin{equation}
        P_q^{(\eta)}(\nu)=\sum_{\substack{r_s,r_t\geq1\\(r_s+r_t)\bmod 3=q}}P_\eta(r_s,r_t|\nu).
    \end{equation}
    Since $r_s+r_t\equiv q\pmod 3$, the subscript of $\mathcal{G}$ is $c_\nu-q$ modulo $3$. Using the same inclusion-exclusion argument as in Eq.~\eqref{eq:Ideal_P_1vac}, we obtain
    \begin{equation}
        \sum_{\substack{r_s,r_t\geq1\\(r_s+r_t)\bmod 3=q}}\frac{(\eta\mu)^{r_s+r_t}}{r_s!r_t!}=\mathcal G_q(2\eta\mu)-2\mathcal G_q(\eta\mu)+\delta_{q,0}.
    \end{equation}
    We then obtain
    \begin{equation}
        P^{(\eta)}_{q}(\nu)=\frac{\mathcal{G}_{c_\nu-q}(2(1-\eta)\mu)\left[\mathcal{G}_q(2\eta\mu)-2\mathcal{G}_q(\eta\mu)+\delta_{q,0}\right]}{\mathcal{G}_{c_\nu}(2\mu)}.
        \label{eq:lossy_phase_class_probability}
    \end{equation}
    The correct phase index is obtained when $q=c_\nu$. Therefore, the probability that the Bell measurement is successful and the Bell label is correctly identified is given by
    \begin{equation} 
        P^{(\eta)}_{\mathrm{corr}}(\nu)=P^{(\eta)}_{q=c_\nu}(\nu). 
    \label{eq:lossy_correct_probability} 
    \end{equation}
    Among the conclusive events given by Eq.~\eqref{eq:lossy_conclusive_probability}, the events not included in the correct phase index identification probability in Eq.~\eqref{eq:lossy_correct_probability} correspond to phase index misidentification. Therefore, the probability of phase index misidentification is
    \begin{equation} 
        P^{(\eta)}_{\mathrm{wrong}}(\nu)=P^{(\eta)}_{\mathrm{conc}}(\nu)-P^{(\eta)}_{\mathrm{corr}}(\nu). 
    \label{eq:lossy_wrong_probability}
    \end{equation}

    Finally, we evaluate the probability that the Bell label is correctly identified when the Bell measurement is successful. When the detection efficiency is finite, no photons are reported in the output mode that is ideally in the vacuum state. Therefore, the shift index $\ell$ is correctly identified for all successful events. In contrast, finite detection efficiency can reduce the total reported photon number and thereby change its value modulo $3$, leading to an incorrect identification of the phase index $\nu$.
    
    For the swapping input in Eq.~\eqref{Eq:InitialTwoBellStates}, the three phase-index contributions are not equally weighted at finite amplitudes. We define
    \begin{equation}
        w_0=\frac{1}{3},\qquad
        w_1=w_2=\frac{\mathcal{G}_{1}(2\mu)\mathcal{G}_{2}(2\mu)}{3\mathcal{G}_{0}(2\mu)^2}.
        \label{eq:swapping_phase_weights}
    \end{equation}
    The swapping success probability is then
    \begin{equation}
        P^{(\eta)}_{\mathrm{swap}}=\sum_{\nu=0}^{2}w_\nu P^{(\eta)}_{\mathrm{conc}}(\nu).
        \label{eq:lossy_average_success}
    \end{equation}
    
    For the entanglement-swapping input, the phase-index components $\nu=0,1,2$ occur with weights $w_\nu$. The probability of a conclusive event with correct Bell-label identification is obtained by averaging $P^{(\eta)}_{\mathrm{corr}}(\nu)$ over the phase index:
    \begin{equation}
        P^{(\eta)}_{\mathrm{corr,swap}}=\sum_{\nu=0}^{2}w_\nu P^{(\eta)}_{\mathrm{corr}}(\nu).
        \label{eq:lossy_average_correct}
    \end{equation}
    Therefore, conditioned on successful Bell-measurement events,
    \begin{equation}
        F^{(\eta)}_{\mathrm{swap}}=\frac{P^{(\eta)}_{\mathrm{corr,swap}}}{P^{(\eta)}_{\mathrm{swap}}}.
        \label{eq:lossy_average_fidelity}
    \end{equation}

    In the large-amplitude limit, the three coherent states can be regarded as an orthogonal qutrit basis. Therefore, the Bell-label identification accuracy in Eq.~\eqref{eq:lossy_average_fidelity} is equal to the fidelity after the Pauli-frame correction determined from the reported Bell label.

    Equations~\eqref{eq:lossy_average_success} and~\eqref{eq:lossy_average_fidelity} show that increasing the amplitude leads to a trade-off between the Bell-measurement success probability and the Bell-label identification accuracy. For ideal detectors, increasing $\mu$ exponentially suppresses inconclusive events, while the Bell label is correctly identified for all conclusive events.
    The situation is different for $\eta<1$. Increasing $\mu$ still suppresses inconclusive events, but more photons are also lost. Detector inefficiency can then cause the total reported photon number modulo $3$ to differ from the ideal value, leading to misidentification of the phase index.
    For any fixed $0<\eta<1$, this effect becomes dominant in the limit $\mu\to\infty$. In this limit, the residue of the reported total photon number $R$ modulo $3$ approaches an approximately uniform distribution over $0$, $1$, and $2$.

    Therefore, the Bell-label identification accuracy approaches
    \begin{equation}
        F^{(\eta)}_{\mathrm{swap}}\longrightarrow \frac{1}{3}.
        \label{eq:large_amplitude_fidelity_limit}
    \end{equation}
    For finite detection efficiency, increasing $|\beta|$ suppresses inconclusive events but can also increase the probability of phase index misidentification. Therefore, the performance of the Bell measurement depends on both the success probability and the Bell-label identification accuracy.

    Figure~\ref{fig:LossyEntanglementSwapping} shows the success probability of entanglement swapping and the Bell-label identification accuracy for finite detection efficiency. As $|\beta|$ increases, the success probability approaches unity. For $\eta<1$, the Bell-label identification accuracy tends to decrease as $|\beta|$ increases and approaches $1/3$ in the large-amplitude limit.

\section{Conclusion}
    In this work, we proposed an all-optical scheme for the generation and Bell measurement of three-component cat qutrits using passive linear optics and PNRDs. A three-component cat state is generated by interfering a pair of two-component cat states with appropriate relative phases at an HBS and conditioning on the detection of a non-zero photon number in one of the output modes. The generation success probability has a maximum at a finite cat-state amplitude.

    Next, we showed that a cat-qutrit Bell measurement can be implemented by interfering the Bell state and a vacuum state at a three-mode beam splitter, followed by photon-number measurement. For ideal detectors, inconclusive events remain at finite amplitudes, but the Bell state is not misidentified in conclusive events. In contrast, for finite detection efficiency, there is a trade-off between the Bell-measurement success probability and the Bell-label identification accuracy, and the optimal amplitude depends on the detection efficiency.

    These proposed methods do not require strong optical nonlinearities, and the two-component cat states required for the generation can be realized with current technology. In addition to the generation of three-component cat states, they can be used to implement a sequence of quantum network operations, including Bell-state generation, Bell measurement, and entanglement swapping. These methods also provide a basis for extending existing photonic quantum information processing based on cat qubits to qutrits.

    In this work, the entanglement swapping success probability does not include the probability of preparing the two initial Bell pairs. The detector model includes finite detection efficiency but does not include dark counts, mode mismatch, phase fluctuations, or transmission loss. Analysis including these effects is left for future work. Hybrid approaches combining single photons and bosonic codes have also been studied~\cite{kwon2014generation,andersen2015hybrid,lee2013near,omkar2020resource,omkar2021highly,lee2024fault,fukui2024resource,kiryu2025linear,kiryu2026linearGKP}. Applying such approaches to cat qutrits may improve tolerance to photon loss and simplify gate operations. The design of large-scale quantum architectures based on cat qutrits also remains an open problem~\cite{lee2024fault,bourassa2021blueprint,walshe2021streamlined,paesani2021scheme,aghaee2025scaling,ostergaard2025octo}. Based on the state generation, Bell measurement, and entanglement swapping considered in this work, the circuit configurations and resource efficiency required for scaling need to be evaluated.

    \textit{Note added.}---During the preparation of this manuscript, we became aware of a related work by Boon et al.~\cite{boon2026generating}. Our work takes a complementary approach, focusing on the exact heralded generation of three-component cat states from two-component cat states using passive linear optics and PNRDs. We also propose schemes for cat-qutrit Bell-state generation, Bell measurements, and entanglement swapping, and investigate the effects of finite detection efficiency.

\section*{Acknowledgements}
    This work was supported by JSPS KAKENHI Grant No. JP26K22746; JST CREST Grant No. JPMJCR24A5; JST Moonshot R\&D Grant No. JPMJMS256E; JST ASPIRE Grant No. JPMJAP2427; JST SPRING Grant No. JPMJSP2123; JST COI-NEXT Grant No. JPMJPF2221; the Center for Spintronics Research Network, Keio University; and the Program for the Advancement of Next Generation Research Projects, Keio University.
    
\section*{Conflict of Interest}
    The authors declare no conflict of interest.

    
\section*{DATA AVAILABILITY} 
    The data that support the findings of this study are available from the corresponding author upon reasonable request.

\bibliography{sample}

\clearpage
\onecolumngrid
\appendix
\section{Phase alignment under photon-number projection}\label{app:PhaseAlignment}
    In this appendix, we derive the phase factors arising from photon-number measurement at port D.

    From Eq.~\eqref{Eq:CoherentStateOverlap}, the overlap between a coherent state and a photon-number state is given by
    \begin{equation*}
    \langle m|\beta e^{i\theta}\rangle=e^{-|\beta|^2/2}\frac{\beta^m e^{im\theta}}{\sqrt{m!}},
    \end{equation*}
    where $\beta$ is a real positive amplitude.
    Therefore, when a component with coherent amplitude $\beta e^{i\theta}$ at port D is projected onto $\bra{m}_D$, the phase factor $e^{im\theta}$ is introduced to that component. In this appendix, we consider the case in which the detected photon number is equal to the integer determining the relative phase of the input state, namely, $m=n$.
    
    For the three nonvacuum components in Eq.~\eqref{eq:Psi_out}, the phases at port D are $\pi/6$, $5\pi/6$, and $\pi/2$, respectively. The corresponding terms also contain the relative phase factors $e^{in\pi/3}$, $e^{-in\pi/3}$, and $1$ originating from the input state. Therefore, after the projection with $m=n$, the resulting phase factors are
    \begin{subequations}
    \begin{equation}
    e^{in\pi/3}\left(e^{i\pi/6}\right)^n=e^{in\pi/3}e^{in\pi/6}=e^{i(2n\pi/6+n\pi/6)}=e^{in\pi/2},
    \end{equation}
    \begin{equation}e^{-in\pi/3}\left(e^{i5\pi/6}\right)^n=e^{-in\pi/3}e^{i5n\pi/6}=
    e^{i(-2n\pi/6+5n\pi/6)}=e^{i3n\pi/6}=e^{in\pi/2},
    \end{equation}
    \begin{equation}
    1\cdot\left(e^{i\pi/2}\right)^n=e^{in\pi/2}.
    \end{equation}
    \end{subequations}
    
    Thus, when $m=n$ photons are detected at port D, the phase factors of the three remaining nonvacuum components are all equal to the common factor $e^{in\pi/2}$. Since this common factor can be factored out as an overall global phase, it does not affect the relative phases of the state remaining at port C. Therefore, port C contains a superposition of three coherent-state components with the same relative phase.

\section{Details of the Bell Measurement}\label{sec:BellMeasurementDetails}
    This appendix gives the details of the cat-qutrit Bell measurement using a three-mode beam splitter and photon-number-resolving detection.
    We write the three coherent-state amplitudes as
    \begin{equation}\label{Eq:App:AmplitudeDefine}
        \beta_j=\bar{\beta}\omega^j,
    \end{equation}
    where $\omega=e^{2\pi i/3}$. To match the phase convention used for the cat-qutrit state in the main text, we choose $\bar{\beta}=-\beta$. We then have
    \begin{equation}\label{Eq:App:AmplitudeTrans}
        \beta_{j+\ell}=\bar{\beta}\omega^{j+\ell}=\omega^\ell\beta_j.
    \end{equation}
    All indices are understood modulo $3$. The cat-qutrit Bell state is defined as
    \begin{equation}\label{Eq:App:QutritBell}
        \ket{\Phi_{\ell,\nu}^{\mathrm{cat}}}_{BC}=\mathcal{N}_{\ell,\nu}\sum_{j=0}^{2}\omega^{\nu j}\ket{\beta_j}_{B}\ket{\beta_{j+\ell}}_{C},
    \end{equation}
    where $\ell=0,1,2$ and $\nu=0,1,2$ are the shift and phase indices, respectively.
    
    To perform the Bell measurement, we introduce an ancillary vacuum mode $E$ and interfere modes $B$, $C$, and $E$ using a three-mode beam splitter. The output-mode annihilation operators are
    \begin{equation}
        \hat{d}_s=\frac{1}{\sqrt{3}}\left(\hat{b}-\omega^{-s}\hat{c}+\omega^{s}\hat{e}\right),\quad (s=0,1,2).
    \end{equation}
    For coherent-state inputs, this transformation gives
    \begin{equation}
        \ket{\alpha}_{B}\ket{\gamma}_{C}\ket{0}_{E}\rightarrow\bigotimes_{s=0}^{2}\ket{\frac{\alpha-\omega^{-s}\gamma}{\sqrt{3}}}_{d_s}.
    \end{equation}
    Therefore,
    \begin{equation}
        \ket{\beta_j}_{B}\ket{\beta_{j+\ell}}_{C}\ket{0}_{E}\rightarrow\bigotimes_{s=0}^{2}\ket{\gamma_s^{(j,\ell)}}_{d_s},
    \end{equation}
    with
    \begin{equation}\label{Eq:App:AmplitudeTmp}
        \gamma_s^{(j,\ell)}=\frac{\beta_j-\omega^{-s}\beta_{j+\ell}}{\sqrt{3}}.
    \end{equation}
    Using Eq.~\eqref{Eq:App:AmplitudeTrans}, we obtain
    \begin{equation}\label{Eq:App:OutputAmplitude}
        \gamma_s^{(j,\ell)}=\frac{\beta_j}{\sqrt{3}}\left(1-\omega^{\ell-s}\right)=\lambda_{s,\ell}\beta_j,
    \end{equation}
    where
    \begin{equation}
        \lambda_{s,\ell}=\frac{1-\omega^{\ell-s}}{\sqrt{3}}.
    \end{equation}
    
    For $s=\ell$,
    \begin{equation}\label{Eq:App:lambdaEqZero}
        \lambda_{\ell,\ell}=0.
    \end{equation}
    Thus, the output mode $d_\ell$ is always in the vacuum state for a Bell component with shift index $\ell$. For the other two output modes,
    \begin{equation}
        |\lambda_{s,\ell}|^2=\frac{|1-\omega^{\pm1}|^2}{3}=1,
    \end{equation}
    where we used $|1-\omega|^2=3$. The coherent-state amplitudes in these two modes therefore have absolute value $|\bar{\beta}|=|\beta|$. Hence, the position of the vacuum output determines the shift index $\ell$.
    
    We next derive the relation between the phase index $\nu$ and the total detected photon number. Expanding each output coherent state in the photon-number basis gives
    \begin{equation}\label{Eq:App:SinglePortCoherentState}
        \ket{\gamma_s^{(j,\ell)}}_{d_s}=e^{-|\lambda_{s,\ell}\beta_j|^2/2}\sum_{n_s=0}^{\infty}\frac{(\lambda_{s,\ell}\beta_j)^{n_s}}{\sqrt{n_s!}}\ket{n_s}_{d_s}.
    \end{equation}
    The joint state of the three output modes is therefore
    \begin{equation}\label{Eq:App:ThreePortCoherentState}
        \bigotimes_{s=0}^{2}\ket{\gamma_s^{(j,\ell)}}_{d_s}=\exp\left[-\frac{1}{2}\sum_{s=0}^{2}|\lambda_{s,\ell}\beta_j|^2\right]\sum_{n_0,n_1,n_2=0}^{\infty}\prod_{s=0}^{2}\frac{(\lambda_{s,\ell}\beta_j)^{n_s}}{\sqrt{n_s!}}\ket{n_0}_{d_0}\ket{n_1}_{d_1}\ket{n_2}_{d_2}.
    \end{equation}
    
    Since $\lambda_{\ell,\ell}=0$, only terms with $n_\ell=0$ remain. In addition,
    \begin{equation}
        \sum_{s=0}^{2}|\lambda_{s,\ell}\beta_j|^2=2|\beta|^2.
    \end{equation}
    Equation~\eqref{Eq:App:ThreePortCoherentState} can therefore be written as
    \begin{equation}\label{Eq:App:ThreePortCoherentStateDefine}
        \bigotimes_{s=0}^{2}\ket{\gamma_s^{(j,\ell)}}_{d_s}=e^{-|\beta|^2}\sum_{n_0,n_1,n_2=0}^{\infty}\delta_{n_\ell,0}\prod_{s\neq\ell}\frac{(\lambda_{s,\ell}\beta_j)^{n_s}}{\sqrt{n_s!}}\ket{n_0}_{d_0}\ket{n_1}_{d_1}\ket{n_2}_{d_2}.
    \end{equation}
    
    We define the total detected photon number as
    \begin{equation}\label{Eq:App:AllPhotonNumber}
        N=n_0+n_1+n_2.
    \end{equation}
    Using $\beta_j=\bar{\beta}\omega^j$, the photon-number-dependent coefficient becomes
    \begin{equation}\label{Eq:App:AmplitudeDefineAfterTrans}
        \prod_{s\neq\ell}(\lambda_{s,\ell}\beta_j)^{n_s}=\bar{\beta}^{N}\omega^{jN}\prod_{s\neq\ell}\lambda_{s,\ell}^{n_s}.
    \end{equation}
    
    Applying the three-mode beam splitter to the Bell state then gives
    \begin{equation}
    \begin{split}
        \ket{\Phi_{\ell,\nu}^{\mathrm{cat}}}_{BC}\ket{0}_{E}\rightarrow&\mathcal{N}_{\ell,\nu}e^{-|\beta|^2}\sum_{n_0,n_1,n_2=0}^{\infty}\delta_{n_\ell,0}\frac{\bar{\beta}^{N}\prod_{s\neq\ell}\lambda_{s,\ell}^{n_s}}{\sqrt{n_0!n_1!n_2!}}\\
        &\times\left(\sum_{j=0}^{2}\omega^{j(\nu+N)}\right)\ket{n_0}_{d_0}\ket{n_1}_{d_1}\ket{n_2}_{d_2}.
    \end{split}
    \end{equation}
    
    The sum over $j$ satisfies
    \begin{equation}\label{Eq:App:SumOmega}
        \sum_{j=0}^{2}\omega^{j(\nu+N)}=\begin{cases}3, & \nu+N\equiv0\pmod{3},\\0, & \nu+N\not\equiv0\pmod{3}.\end{cases}
    \end{equation}
    Therefore, a photon-number detection outcome has a nonzero probability amplitude only when
    \begin{equation}
        \nu+N\equiv0\pmod{3}.
    \end{equation}
    The phase index is thus determined from the total detected photon number as
    \begin{equation}
        \nu\equiv-N\pmod{3}.
    \end{equation}
    
    Thus, the shift index $\ell$ is determined by the position of the vacuum output mode, while the phase index $\nu$ is determined by the total detected photon number modulo $3$.

\end{document}